\documentclass[aps,pra,reprint,floatfix]{revtex4-2}

\usepackage{amssymb}
\usepackage{amsmath}
\usepackage{amsfonts}
\usepackage{graphicx}

\renewcommand{\vec}[1]{\boldsymbol{#1}}

\newcommand{\vR}{\vec{R}}
\newcommand{\va}{\vec{a}}

\newcommand{\EA}{\text{EA}}

\newcommand{\iket}[1]{|#1\rangle}

\newcommand{\ibraketop}[3]{\langle#1|#2|#3\rangle}

\newcommand{\Complex}{(LiCl)$_2$(O$_2$)$_2$(CS$_2$)$_2$}

\usepackage[normalem]{ulem}
\usepackage{color}
\usepackage{xcolor}

\definecolor{okgreen}{rgb}{0.1, 0.5, 0.1}

\newcommand\highlight[1]{\textcolor{blue}{#1}}
\newcommand\All\highlight
\newcommand{\comment}[1]{}

\begin{document}

\title{Planar counter-examples to the convexity conjecture of electronic structure theory: \\ A step toward experimental realisation of a surprising phenomenon}

\author{Tim Gould}
\affiliation{Quantum and Advanced Technology Research Institute,
  Griffith University, Nathan, Qld 4111, Australia}
\email{t.gould@griffith.edu.au}
\author{Andrew C. Burgess}\affiliation{School of Physics, CRANN Institute and AMBER Research Centre, 
Trinity College Dublin, The University of Dublin,
Ireland}
\affiliation{School of Physics, University College Dublin, Dublin 4, Ireland}
\author{David D. O'Regan}\affiliation{School of Physics, CRANN Institute and AMBER Research Centre, 
Trinity College Dublin, The University of Dublin,
Ireland}
\author{Leeor Kronik}\affiliation{Department of Molecular Chemistry and Materials Science, Weizmann Institute of Science, Rehovoth 76100, Israel}

\begin{abstract}
A foundational principle in physical sciences is that replicating a system should not change its properties.
In the quantum theory of molecules this feature is known as ``size-consistency'' and is closely tied to a long-standing ``convexity conjecture'', namely that the energy required to remove an electron from a molecular system is always greater than the energy gained by adding one.
Very recent work by Gonz\'ales and Ayers [\emph{J. Phys. Chem. Lett.} 17, 9, 2524–2529 (2026)] has provided the first electronic counter-examples to the convexity conjection, which had previously survived intensive experimental and theoretical scrutiny since Mendeleev's pioneering work in the 1860s.
Here, we reveal the existence of multiple \emph{planar} counter-examples, in the form of a (LiCl)$_2$(O$_2$)$_2$(CS$_2$)$_2$ supra-molecular complex, as well as 34 additional candidates based on atoms. 
Importantly, such planar counter-examples provide a stringent test of quantum super selection rules in an experimentally favourable setting, because the planar structure makes them amenable to optical tweezing and they macroscopically differ depending on whether super selection holds.
These convexity-violating systems 
also exhibit many unusual features, including negative fundamental gaps, trion and penton quasiparticles, negative generalized exciton binding energy, and violation of size-consistency, i.e., of energy extensivity. 

\end{abstract}

\maketitle

\section{Introduction}

A basic assumption of the scientific method is that repeating an experiment in parallel or in series should yield identical results. 
That is, replication of a system should not change its properties, provided that the replicas are sufficiently far apart to avoid interference.
In electronic structure theory (i.e., quantum mechanical solutions of the molecular Schr\"odinger equation) this replication condition is known as size-consistency~\cite{MartinBook}.
For electronic systems, we can specify what `sufficiently far apart' constitutes.
Quantum interference between molecules is expected to be negligible on the scale of nanometres due to exponential decay of the wave function.
Classical electro-magnetic field effects (e.g., between ionic charges or  molecular dipoles) can interfere on longer length scales via power laws.

Size-consistency is intimately tied to the energetic properties of molecules.
To understand this relationship, consider the electronic ground state of two far-distant water molecules, with twenty electrons shared between them.
Size-consistency dictates that the two water molecules should behave like twice a single neutral water molecule, with ten electrons.
However, the ground state of the dimer can be formed from two neutral waters (with 10 electrons each, for an energy $2E^{10}$) or from paired ions (e.g., a cation with 9 electrons and an anion with 11 electrons, for an energy $E^{9}+E^{11}$).
It follows that the condition $2E^{10}<E^{9}+E^{11}$ (etc.) is \emph{required} for the ground state to be locally neutral, and thus size-consistent with the single water case.
That is, the energy must be convex 
(in fact, ``strictly convex'', i.e., excluding the possibility of equality) with respect to electron number.
Otherwise, size consistency is violated.

Generally, size-consistency dictates that the ionization energy (IE) of a given molecule is greater than its electron affinity (EA), and that this must also be true for all of its ions.
In the case of water, this condition is $\text{EA}=E^{\text{H$_2$O}}-E^{\text{H$_2$O$^-$}}=E^{10}-E^{11}<\text{IE}=E^{\text{H$_2$O$^+$}}-E^{\text{H$_2$O}}=E^{9}-E^{10}$, and follows from the fact that size-consistency dictates that $2E^{10}<E^{9}+E^{11}$.
Mathematically, it can be phrased as \begin{align*}
    &\EA^N\equiv (E^N-E^{N+1})
    \underset{\text{convex}}{<}
    \text{IE}^N \equiv (E^{N-1}-E^N)
\end{align*}
where $N$ indicates an arbitrary number of electrons (i.e., this covers ionized species as well).
It may be re-expressed as a convexity condition,
\begin{align}
    0 \underset{\text{convex}}{<} \text{FG}^N\equiv E^{N-1} + E^{N+1} - 2E^N\;,
    \label{eqn:ConvConj}
\end{align}
dictating that the fundamental gap, $\text{FG}^N\equiv \text{IE}^N-\text{EA}^N$, must be positive.

Eq.~\eqref{eqn:ConvConj} can be motivated quite simply via screening arguments, as each new electron added to a system is attracted by a weaker net charge and a consequently shallower potential well.
An enormous body of evidence -- including all known atoms and molecules to date --  motivated a long-standing conjecture that Eq.~\eqref{eqn:ConvConj} is a direct consequence of the quantum mechanics of Coulomb interactions.
For example, the textbook of Dreizler and Gross~\cite{Gross90} states that ``this condition is known to be satisfied for all Coulomb systems although a general proof does not exist'', while the textbook of Parr and Yang~\cite{Parr89} notes that ``For atoms and molecules, no counter-example is known \ldots although a first-principles proof has never been given.''
Despite attempts~\cite{Gonis2014}, as well as a recent proof that
convexity holds in density-functional theory given ostensibly reasonable  
pre-conditions~\cite{Burgess2023}, the reason that a universal proof has never been provided is that the conjecture is not true.

\section{Counter-examples that violate the convexity condition}

The convexity conjecture had  withstood 160 years of scrutiny since Mendeleev's pioneering work on the periodic table -- every known ion of every known molecular system has, until very recently, yielded a convex energy.
The conjecture was not immune to attacks, however.
The first chink in the armour of  Eq.~\eqref{eqn:ConvConj} came from pseudo-violation within the negative-$U$ regime~\cite{Coutinho2020} of defects.
Negative-$U$ \emph{locally} violates convexity by means of coupling between electronic and nuclear degrees of freedom.
However, the resulting quasi-particles, which interact with their surroundings, are not pure states and are therefore not subject to strict conservation laws.
It was also recently observed~\cite{Goshen2026-xt} that atomic Fe$^{7+}$ violates convexity if its net spin polarization is constrained to $S=\tfrac32$; here the violating case is an excited state and so is also outside the strict terms of the conjecture.

In terms of pure states, Lieb~\cite{Lieb1983} showed that Eq.~\eqref{eqn:ConvConj} could be violated by choosing a simplified electron-electron interaction other than the physical Coulomb one, with Ayers recently providing an updated bound~\cite{Ayers2024}.
The most major chink came from work by Di Marino {\it et al.}\ \cite{DiMarino2024}, who revealed that Coulombic interactions \emph{can} lead to violation of convexity, but within a lattice model comprising non-integer values of nuclear charge.
The two aforementioned examples 
breach the size-consistency pre-condition
in the proof of Ref.~\onlinecite{Burgess2023}, and
hence fall outside of its scope.
None of these known cases are truly `chemical', in the sense of having integer charges on electrons and nuclei.

The armour was finally broken in 2026 by Gonz\'alez and Ayers~\cite{Gonzales2026}, who showed that certain multiply-charged anionic F$_n$Br$_m$ clusters, with atoms separated by 50--100~{\AA} distances, can violate Eq.~\eqref{eqn:ConvConj}.
Their work provides clear counter-examples to the long-standing convexity conjecture, and reveals that the conjecture does not hold due to the possibility of a purely electronic mechanism. 

\subsection{Uncovering a planar counter-example}

A practical limitation of the work of Gonz\'alez and Ayers on F$_n$Br$_m$ clusters is the lack of an obvious route toward experimental validation of convexity violation.
The critical issue is that control of atom positions in three-dimensional space -- as required by their cluster -- is extremely difficult (if not impossible) to achieve experimentally.
In this work, we proceed to show that a \emph{planar} complex involving a pair each of the 
experimentally-available molecules LiCl, O$_2$, and  CS$_2$  [henceforth {\Complex}] -- and 34 additional candidates based on atoms -- also violate the convexity conjecture.
Crucially, the planar arrangement is amenable to laser-cooling techniques~\cite{Mitchell1998,Britton2012}. Therefore, while still far from trivial, it can  provide a route toward an experimental demonstration.
Furthermore, in Section~\ref{sec:Implications}, we discuss important implications of such experiments that provide insights into quantum mechanics.

Our basic premise is that, in light of the above-discussed survey, especially the screening argument, convexity is hard to defeat in a single molecule. Instead, we consider a planar heterogenous system, comprised of well-separated molecules but exhibiting similar behaviour to the convexity violating lattice model of Di Marino \emph{et al}~\cite{DiMarino2024}.
As discussed in detail below, this potentially allows for lower electron affinity values.
Convexity violation may then become possible via energetic destabilization, through Coulomb interactions between charged parts of the system, that lead to significant charge rearrangement at certain total charge values. With this in mind, we proceed as follows.

\begin{figure}[t!]
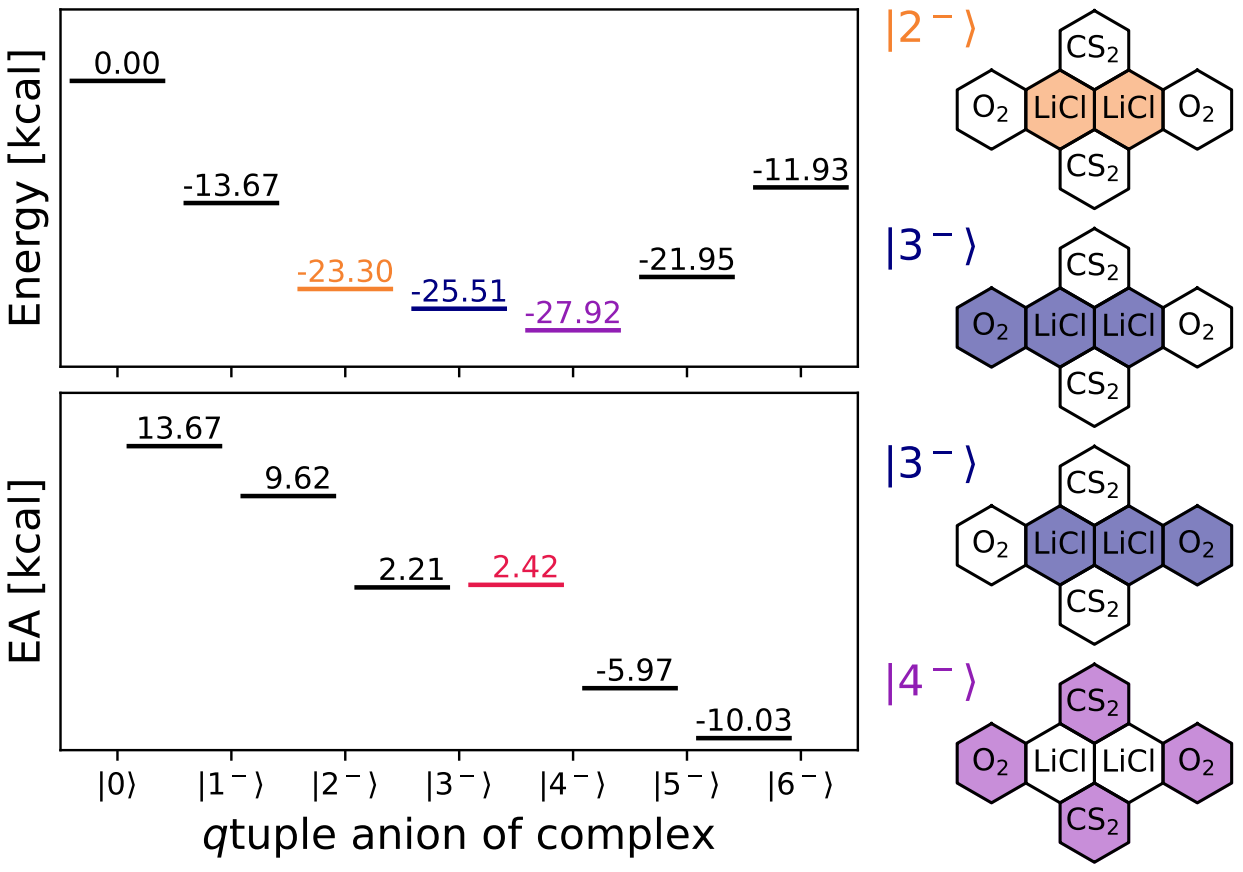

    \includegraphics[width=\linewidth]{{{FigEnergiesStates_LiCl_O2_CS2}}}%
    \caption{Relative anion energies (top) and electron affinities (bottom) of {\Complex} reveal violation (shown as red) of the convexity conjecture in the triple anion.
    Right side illustrations identify (through shading) the 
    excess  
    charge locations in the double, triple \textcolor{black}{(where the two charge arrangements in the
    degenerate ground state are depicted)} and quadruple anions.
    \label{fig:Energies} }
\end{figure}

\subsubsection{Step 1: mapping real molecules to a lattice problem}

The first step towards constructing our counterexample is to create chemically realistic  counterparts to the model of Di Marino {\it et al.}~\cite{DiMarino2024} by assuming a complex of well-separated molecules, $M_I$, located around a center position $\vR_I$, each of which can accept one but not two electrons. 
Let $\iket{\psi_I}$ and $\iket{\psi_J^-}$ be the many-electron wave functions for the isolated molecule $M_I$ and molecular anion $M_J^-$, respectively. 
Then, let $\va^q$ be the set of 
indices that describe the state of $q$ molecules that are in their anionic ground state.
For sufficiently large distances, quantum interference and antisymmetry can be ignored and the electronic wave function of a negatively charged complex with $q$ excess electrons (a $q$-ple-anion) may be described by the product state 
\begin{align}
    \iket{\Psi^{q-}(\va)}:=\prod_{I\notin \va}\iket{\psi_I}\prod_{J\in \va}\iket{\psi_J^-}\;,
\end{align}
where the label $\va$ serves as a quantum number for {any} $q$-ple-anion of the overall system  and we use $\va^q$ to indicate a ground state. 

The neutral ground state of the complex has an energy $E_0=\ibraketop{\Psi^0}{\hat{H}}{\Psi^0}=\sum_I E_I$, that is equal to the sum of molecular ground state energies.
The leading order change in ground state energy (in atomic units) upon creating a $q$-ple-anion of the complex is, therefore,
\begin{align}
\Delta E^{q-}(\va^q,\{\vR\}):=\ibraketop{\Psi^{q-}(\va^q)}{\hat{H}}{\Psi^{q-}(\va^q)}-E_0&
\\
=\sum_{J\in \va^q} 
 \Big( -\EA_J
    + \sum_{J<J'\in \va^q}\tfrac{1}{|\vR_{J}-\vR_{J'}|} \Big)&\;.
    \label{eqn:DEClassical}
\end{align}
That is, the energy is lowered by the electron affinities (EA$_J$) of the charged particles, but raised by the increased Coulomb repulsion between the excess electrons.
We note that the quantum mechanical assumptions behind Eq.~\eqref{eqn:DEClassical} forbid the superposition of wave functions involving different charges, and so dictate that local charges must be integer.
Section~\ref{sec:QSSR} below addresses the implications of allowing such superpositions.

The change in ground state energy is given by
\begin{align}
    \Delta E_0^{q-}(\{\vR\})=&
    \min_{\va^q}\Delta E^{q-}(\va_q,\{\vR\}),
    \label{eqn:DE_Classical}
\end{align}
where $\min_{\va^q}$ stresses that the specific charge arrangement, $\va^q$, of the ground state may vary with $\{\vR\}$.
Importantly, Eq.~\eqref{eqn:DE_Classical} provides a ``real chemistry'' analogue to the electron lattice picture of Di Marino \emph{et al.} \cite{DiMarino2024}, cf.\ their Eq.~(19). We therefore explore further the chemical analogue to a convexity-violating case they pursued, namely triple anions ($q=3$) of a six-molecule complex.

\subsubsection{Step 2: screening via leading order quantum mechanics}

The second step is to identify a set of molecules that individually only bind one extra electron, yet which cannot bind a second electron, and for which the overall triple-anion violates convexity, i.e., \begin{align}
    \text{FG}^{3-}:=
    \min_{\{\vR\}}&\Big[
    \Delta E_0^{2-}(\{\vR\}) + \Delta E_0^{4-}(\{\vR\})
    \nonumber\\&
    - 2\Delta E_0^{3-}(\{\vR\}) \Big] < 0\;.
    \label{eqn:Violation}
\end{align}
A screening process over experimental electron affinity measurements, as reported on the NIST database~\cite{NIST:EA}, lets us identify {\Complex} as a prime candidate for violation [Eq.~\eqref{eqn:Violation}].
The successful conclusion of this search is shown in Figure~\ref{fig:Energies} -- noting that the energies include higher-order corrections to be discussed later.
We find that arranging the molecules with LiCl at $\pm 40.958$~{\AA} and O$_2$ at $\pm 98.696$~{\AA} on the $x$-axis and CS$_2$ at $\pm 40.582$~{\AA} on the $y$-axis, allows for convexity violation by a tiny 0.21~kcal/mol (or $106$~K or, in electronic structure terms, a negative fundamental gap of $\sim 10^{-2}$~eV).
As shown in Figure~\ref{fig:Energies}, the violation is facilitated by rearrangement of charge, from LiCl to CS$_2$, in the quadruple anion, which gives it a lower energy than would otherwise be expected, thereby vindicating the above-defined premise of our search.

The charge rearrangement is a crucial feature of conjecture violation, one which imposes bounds on both the allowed electron affinities of atomic and molecular components and on the the required distances between them.
Generally speaking, the electron affinitites of components must have ratios close to those identified previously~\cite{DiMarino2024} (being $2.17/2.00$, $2.17/1.41$ and $2.00/1.41$), while the spacing between components must provide electron-electron interaction energies of a similar magnitude to differences in affinities.
The right conditions allow the quadruple anion to lower its energy by reconfiguring charge compared to the double anion.
By contrast, the triple anion can only partially rearrange charge,  raising its energy relative to the average of double and quadruple anions.
Despite these conditions being difficult to meet, they do provide freedom to vary the components and spacing within a narrow range.
In Section~\ref{sec:Atoms} we exploit this freedom to identify additional counter-examples.

\begin{figure}[t!]
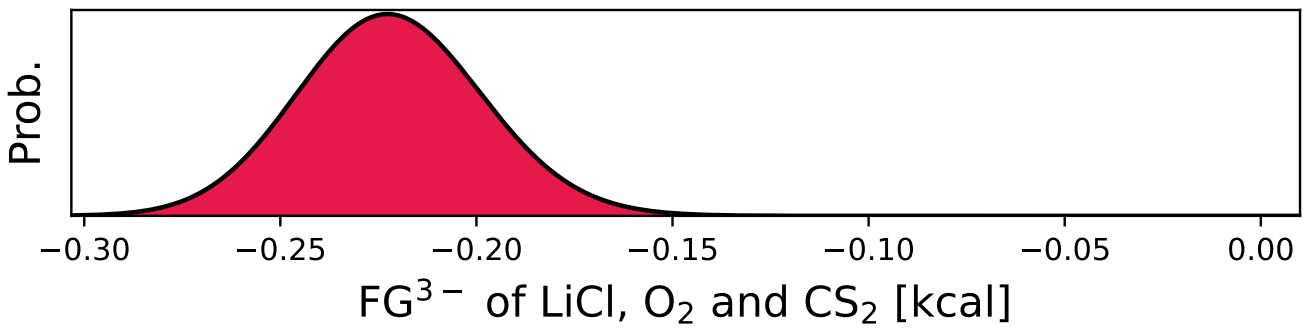

    \includegraphics[width=\linewidth]{{{SubfigProb_NIST_CS2}}}\\
    \caption{
    {\bf (top)} Probabilty distibution of the optimal value of Eq.~\eqref{eqn:Violation} for all deviations to the EA for LiCl, O$_2$ and CS$_2$, using experimental errors as $2\sigma$ deviations~\cite{LiCl-Reference,O2-Reference,CS2-Reference}. 
    Red shaded region indicates violations of
    the convexity condition.
    \label{fig:Errors} }
\end{figure}

\begin{table}[b!]
    \centering
    \begin{ruledtabular}\begin{tabular}{c|rrrr}
    Charge ($-$) & Eq.~\eqref{eqn:DEClassical} & Quadrupole & Dipole 2 & vdW \\\hline
       2 &   -23295 &  -4.3 &   1.8 &  -0.1 \\ 
       3 &   -25496 & -10.1 &   2.5 &  -0.1 \\ 
       4 &   -27920 & -12.6 &  13.3 &  -0.0 \\ 
\hline
$\Delta$ &     -223 &   3.3 &  10.1 &   0.0 \\ 
\end{tabular}\end{ruledtabular}
    \caption{Breakdown of anion energies [cal/mol] by decreasing power law contributions. $\Delta$ is the contribution to the FG.
    }
    \label{tab:EnergyDetails}
\end{table}

\subsubsection{Step 3: including higher-order quantum effects}

The final step is to improve the accuracy of our model, and so ensure that our conclusions are robust.
To that end we recognise that: (a) the experiments have error bars and (b) that  Eq.~\eqref{eqn:DE_Classical} is just the leading order energy.
(a) can be addressed by sampling distributions of electron affinities that incorporate the error bars.
Figure~\ref{fig:Errors} shows the results of this sampling, which reveals that convexity violation is almost certain, unless broken by higher order contributions.
Crucially, (b) can be evaluated at the level of inter-molecular perturbation theory due to the large ($\sim\!55$~\AA) distances between individual molecules.
In descending power-law order these additional interactions come from dipoles, magnetic fields from O$_2$, quadrupoles, second-order dipolar interactions, and dispersion (van der Waals) forces.
Note that we ignore energy terms coming from the need to fix the molecules in place, which is necessary for making a purely electronic argument
for lack of convexity. In the absence of such fixing, charged fragments will drift apart and convexity will ultimately be restored. In other words, whereas in a negative-$U$ defect convexity is broken because the nuclei move, here it is broken because the nuclei do \emph{not} move
(or do so sufficiently slowly).

Aligning the molecules so that their dipoles lie on the $z$-axis lets us eliminate the dipole-dipole contribution.
The O$_2$-O$_2$ magnetic interaction -- the strongest within the complex -- is $\sim 0.01$~eV at 6~{\AA}~\cite{Obata2013} and therefore $\ll 1$~cal/mol at the distances in the complex.
The remaining higher order terms arise from quadrupoles, second-order dipolar- and dispersion interactions, each of which can be evaluated from electron densities $n$ and $n^-$ or response functions $\chi$ and $\chi^-$, respectively, of the neutral molecule and its anion.
An additional complication is that both LiCl and O$_2$ are linear molecules and the resulting degeneracies also need to be accounted for in the perturbation treatment to avoid contaminating $n^{(-)}$ and $\chi^{(-)}$ by spurious symmetry breaking.
We therefore evaluate properties of neutral molecules and anions using \emph{symmetry-preserving ensemble} density functional theory~\cite{Gould2026} calculations with the high-quality $\omega$B97-X \cite{DFA:wb97x} approximation.
Full details of our calculations are provided in the Supplementary Material and additional references therein~\cite{wiki:EA,HNO3-Reference,Casimir1948,Gould2016-CP}.

We use the resulting densities to predict the quadrupole interactions and use the resulting \emph{bare} response ($\chi_0^{(-)}$) to establish bounds  on the other terms.
Results are summarised in Table~\ref{tab:EnergyDetails}. 
Importantly, the additional calculations reveal that the higher order quantum effects contribute at an order of magnitude below the convexity violation and therefore do not change our conclusions.
Thus, {\Complex} is a convenient planar counter-example, yielding the anion energies and charge distributions shown in Figure~\ref{fig:Energies}.

\subsection{Uncovering atomic counter-examples}
\label{sec:Atoms}

\begin{table}
\begin{ruledtabular}\begin{tabular}{cccrr}
Atom A & Atom B & Atom C & FG [kcal/mol] & Dist. [{\AA}]\\
\hline
O & Ni & Si & -0.4403 & 58.4 \\
O & Ge & Si & -0.3559 & 65.6 \\
O & Cu & Si & -0.3510 & 72.8 \\
H & V  & Cr & -0.3465 & 82.4\\
As & Na & P & -0.3439 & 72.0 \\
\end{tabular}\end{ruledtabular}
\caption{Atomic combinations with the greatest identified violations of convexity.
The reported distance is the average distance between nearest neighbours.}
\label{tab:Atoms}
\end{table}

Finally, we assume that the observed small contribution from higher order terms in {\Complex} justifies the use of the simplified model when screening other cases with similar inter-molecular distances.
We therefore also explored, at the level of Eq.~\eqref{eqn:DEClassical}, whether or not other complexes might provide alternative planar counter-examples.
Numerically scanning atomic alternatives revealed 34 additional candidates with violations, ranging from a tiny 64~cal/mol (32~K) to a larger 0.44~kcal/mol (221~K).
The large number of cases suggests that some (possibly most) of these atomic complexes will also violate convexity within a full quantum treatment.

The five most ``violating'' atomic candidates are summarised in Table~\ref{tab:Atoms}, including an example with negative FG in the high cryogenic range yet a remarkably familiar combination of elements: O$_2$Ge$_2$Si$_2$.
A complete list, including detailed geometries, of identified atomic counter-examples is provided in Supplementary Tables~I and II.
The list includes relatively light-element examples that may be more amenable to advanced quantum chemistry analysis, and relatively heavy-element examples that may be more amenable to optical tweezing.

\section{Implications}
\label{sec:Implications}

With our counter-example defined, we are now ready to consider its implications to our understanding of quantum physics in 
Coulombic systems.
Crucially, these implications cover a range of fields, ranging from condensed matter physics through to particle physics.
This range reflects the centrality of size-consistency and the convexity conjecture to our understanding of electronic (or more generally, leptonic) systems.

\subsection{Quasiparticles and excitations}

The first major implication concerns exotic behaviour allowed by violation of Eq.~\eqref{eqn:ConvConj}.
Charge locations in the ground
states of the system, with different overall charge, are depicted in Fig.~\ref{fig:Energies}. 
Low-lying neutral excitations of the triple anion, depicted in the figure,  would generally
involve charge-transfer between the molecules.
On the one hand, the lowest-energy hole quasiparticle in the degenerate 3-anion is shared between the O$_2$ molecules -- a conventional behaviour.
On the other hand, the lowest-energy electron quasiparticle seems to be undefined in this system,  since its creation involves a mix of electron addition \emph{and} removal across different molecules -- a highly unconventional behaviour.
This ambiguity can be resolved by considering the electron quasiparticle to be a negative penton~\cite{Qi25,Akimov2004,Ye-penton,Barbone-penton,Chen-penton,Hao-penton,h2l7-w3cj}, also referred to as a negatively charged bi-exciton, i.e.,  a composite of an electron quasiparticle and two excitons, or of three electrons and two holes %
\footnote{
Note, the triple anion ground state is near-degenerate with many more triple anion states at  higher energies; which  still fall within the non-convex  region. It is worth considering the nature of the  lowest-energy charged quasiparticles in these also, and in no case did we find a conventional electron-hole pair. 
Instead, the states harbour either an electron penton and hole, electron and hole penton, or an electron trion and hole trion (i.e., a charged particle with one exciton).
The consitutent charges in each case reside on different molecular sites.}.

Consequently, the neutral excitation in  the triple anion (and any statistical ensemble of its low-energy states)
is tri-excitonic~\cite{Scharfsmll.202509793,10.1021jp070223c,PhysRevB.90.241411}
in character, i.e., combines three excitons confined within the cluster.
The binding energy of this generalized exciton 
is defined as the difference, $E^{3-}_\textrm{binding} \equiv  
\textrm{FG}^{3-} - \Delta E^{3-}$,  between
the fundamental gap and the  corresponding
neutral excitation energy $\Delta E^{3-}$.
Given that $\textrm{FG}^{3-}$ is negative but $\Delta E^{3-}$ is positive, we arrive at the unusual situation of a negative overall binding energy for this  tri-exciton, i.e., the system exhibits effective electron-hole \emph{repulsion}.

This quasiparticle picture provides a complementary view of the non-convexity associated with the triple anion.
From the perspective of an excitation of the lowest energy double anion, going to the 4$^-$ one 
via any low-lying 3$^-$ one, we always create an anti-bound, or  net repulsive (i.e., negative binding energy) bi-exciton in the process, and in  that sense the 3$^-$ anion can be said to harbour such a built-in bi-exciton in its ground state.
As a result, $E^{3-}$ is higher in energy than may otherwise be expected.%

In recent years, the class of solid state
systems known as excitonic insulators has attracted great interest~\cite{PhysRev.158.462,Kaneko2025,Varsano-excitonic}. These are materials that exhibit 
excitonic order in their ground state, and our proposed 
system in the $3^-$ state 
appears to be something of a 
molecular analogue of those, albeit  
with special ordering. 
This suggests the 
intriguing possibility
that a bi-excitonic 
condensed-matter system,
for example comprising two
appropriately arranged and spaced
excitonic-insulator layers, 
could be engineered to exhibit
macroscopic energy non-convexity.

\subsection{Support for the ``negative-$U$'' regime}

Importantly, our counterexamples provides a compelling case for the general concept of negative-$U$ defects in semiconductors~\cite{PhysRevLett.45.1733,PhysRevB.21.5662,Watkins_1980,Coutinho2020}.
The present system exhibits \emph{global} non-convexity,  which is a much more stringent condition than \emph{localized} energy non-convexity within a spatial region or quasiparticle subspace.
Given that the former can exist purely electronically
(due to frustration effects more so than exotic screening), it  seems assured that the latter can also exist, even in the absense of coupling to phonons or light.

\subsection{Tests of quantum super selection rules}
\label{sec:QSSR}

The next implications we consider relate the non-convexity to quantum super selection rules (SSRs).
Specifically, the charge SSR (Q-SSR) introduced by Wick, Wightman and Wigner~\cite{Wick1952} that excludes coherent superpositions of electronic wave functions with different electron numbers.%
~\footnote{Note, they also violate lepton-number-SSRs, which are essentially equivalent to Q-SSRs in these complexes.}
Violation of Q-SSR has never been observed, despite extensive and costly testing~\cite{takenaka2020search,acharya2026first,fonseca2020violation}.

{\Complex} can test Q-SSR because it has a macroscopically different temperature-dependent electric field depending on whether Q-SSR is obeyed or not.
Briefly, we have so far assumed that Q-SSR applies to our systems so that the ground state of the triple anion is a pure state.
However, if Q-SSR is false then the ground state solution of the triple anion is actually a superposition of double and quadruple anions.
The low-temperature behaviour of these two casies is  therefore dramatically different.
If Q-SSR is true then we obtain a mixture of triple anions, with approximately one excess electron on each of the LiCls and half on  each O$_2$ (see Figure~\ref{fig:Energies}).
If it is false we obtain a mixture of the double and quadruple anions with approximately half an electron on all molecules.
These different charge arrangements therefore yield macroscopically different electric fields and provide an experimental test of Q-SSRs.
Deeper analysis is detailed in Supplementary Section~III and Supplementary Figure~2.

\subsection{Reinterpreting size-consistency in electrons}

We finally note that the non-size-consistency (or non-extensivity in physics terms) of the triple anion in our counterexample, has implications when considering replication at a distance of the molecular cluster. 
In the absence of symmetry breaking, the system comprising two very well separated replica triple anions can lower its energy, due to non-convexity, by relaxing to a superposition of a state in which one cluster is locally in the double anion and the other is in the quadruple anion; and form a superposition with a degenerate counterpart with the anions exchanged.
Due the use of replicas, such a superposition is permitted irrespective of whether Q-SSR holds, unlike the superposition of double and quadruple anions, which Q-SSR forbids.

Crucially, such a solution resides in the convex region for the two-replica system (or single replica, if Q-SSR is violated), but is in a non-convex region of the constituent single replica (if Q-SSR holds).
In the well separated limit, this also implies cluster-local non-convexity of the total energy, and hence in the DFT context ensemble $v$-representability only at precisely equal charge on each cluster but not at any slight deviation from that. 
Further complications are expected to arise in the modelling of systems of this kind within a Kohn-Sham or related single-particle framework~\footnote{This is due to the aforementioned breakdown of some of the single-particle quasiparticles in the system, i.e., cases where an additional electron not only carries a positive screening cloud but a whole exciton's worth of charge displacement.
It might be possible to recover the correct symmetry of the interacting ground state by permitting non-Aufbau solutions to the Kohn-Sham system (such situations are already
well known to  specialists~\cite{Bauernschmitt1996,PhysRevA.110.L020802,Goddard1999}) 
but this remains for future investigation.}, see also Refs.~\cite{Bauernschmitt1996,PhysRevA.110.L020802,Goddard1999}.

\section{Conclusions}

To conclude, this work has provided a planar supra-molecular counter-example, \Complex, to the 160 year old convexity conjecture [Eq.~\eqref{eqn:ConvConj}] that has more  experimentally  
favourable
properties than another very recently discovered counter-example~\cite{Gonzales2026}.
We also identified 34 additional planar possibilities based on atom complexes providing a rich  pool of candidates for potential experimental realisation.

Crucially, the large number and variety of existing planar counter-examples opens the possibility that an experimental demonstration using rapidly evolving optical tweezing techniques~\cite{Parsons2015,Blums2018} -- including transient or time-resolved ones -- may soon be realised.
Furthermore, the existence of counter-examples to the convexity conjecture suggests that more practical molecular systems may be `engineered' (e.g.,  via a linkage structure) to have extremely exotic quantum physics -- especially since pseudo-violation at room temperature may be sufficient to demonstrate or expoit key results.
Given the importance of the (violated) convexity conjecture, these directions should be pursued as a matter of utmost importance.

Furthermore, several key implications of our work have already been discussed, including impacts on condensed matter, fundamental quantum physics (i.e., Q-SSR), and electronic structure theory.
No doubt there are many other impacts, as size-consistency (and related physics which follow from convexity) are foundational assumptions of the quantum mechanics of electrons that, we now know, are not universally correct.

\vspace{3mm}

\acknowledgments
TG and LK were supported by an Australian Research Council (ARC) Discovery Project (DP200100033).
TG was supported by an ARC Future Fellowship (FT210100663).
LK is additionally supported by the Israel Science Foundation, the Aryeh and Mintzi Katzman Professorial chair and the Helen and Martin Kimmel Award for Innovative Investigation.
AB was supported by Taighde-Éireann -- Reserach Ireland 
under Prime Award No. 12/RC/2278$\_$P2, which is co-funded by the European Regional Development Fund.
Computing resources were provided by the Australian National Computing Merit Application Scheme (NCMAS sp13).

\bibliography{Convexity}

\end{document}


\title{Supplementary material for 
``Planar counter-examples to the convexity conjecture of electronic structure theory: \\ A step toward experimental realisation of a surprising phenomenon''}

\author{Tim Gould}\affiliation{Qld Micro- and Nanotechnology Centre, %
Griffith University, Nathan, Qld 4111, Australia}
\email{t.gould@griffith.edu.au}
\author{Andrew C. Burgess}\affiliation{School of Physics, CRANN Institute and AMBER Research Centre, 
Trinity College Dublin, The University of Dublin,
Ireland and \\School of Physics, University College Dublin, Dublin 4, Ireland}
\author{David D. O'Regan}\affiliation{School of Physics, CRANN Institute and AMBER Research Centre, 
Trinity College Dublin, The University of Dublin,
Ireland}
\author{Leeor Kronik}\affiliation{Department of Molecular Chemistry and Materials Science, Weizmann Institute of Science, Rehovoth 76100, Israel}

\maketitle\newpage

\section*{Contents}

Supplementary material for ``Planar counter-examples to the convexity conjecture of electronic structure theory:  A step toward experimental realisation of a surprising phenomenon'' by Gould \emph{et al}.
Contains additional details and analysis on:
\begin{enumerate}[label=\textnormal{\Roman*.}]
    \item Identifying the {\Complex} complex that violates the convexity conjecture;
    \item Identifying atomic complexes that violate the convecity conjecture;
    \item Thermal ensembles as tests of Q-SSR;
    \item Consequences for exact DFT.
\end{enumerate}

\FloatBarrier
\clearpage

\section{Identifying the {\Complex} complex that violates the convexity conjecture}

As discussed in the main text, our goal is to identify a molecular system obeying,
\begin{align}
    \text{FG}^{3-}:=
    \min_{\{\vR\}}&\Bigg[
    \Delta E^{2-}(\{\vR\}) + \Delta E^{4-}(\{\vR\})
    - 2\Delta E^{3-}(\{\vR\}) \bigg] < 0\;.
    \label{eqn:Violation}
\end{align}
Specifically, we require a set of molecules satisfying:
{\bf Condition A} -- electron affinities must allow a negative solution of Eq.~\eqref{eqn:Violation};
{\bf Condition B} -- higher order quantum corrections must not restore positivity.

\subsection*{Condition A}

{\bf Condition A} may be satisfied by recognising that uniformly scaling the EAs in Eq.~2 of the main text [or Eq.~(19) of \cite{DiMarino2024}] is equivalent to uniformly changing their distances.
Thus, so long as we can find a set of EAs whose ratios are close to $2.17/2.00$, $2.17/1.41$ and $2.00/1.41$ [from Eq.~(24) of Di Marino et al\cite{DiMarino2024}] we can potentially find a geometry that violates convexity.

We therefore first carry a database search for molecules with the appropriate EA ratios by comprehensively testing all combinations of EAs tabulated at Wikipedia~\cite{wiki:EA}.
The search reveals that LiCl, O$_2$ and HNO$_3$ is the \emph{only} set of molecules in the table whose electron affinities are sufficiently close to the target ratios.
Optimizing their locations demonstrates that they can indeed give a negative solution to Eq.~\eqref{eqn:Violation}, but the result is a tiny $-0.16$~kcal/mol violation (compared to EAs of $10$--$14$~kcal/mol) for an arrangement in which each molecule is approximately 50~{\AA} distant from its nearest neighbour(s).

Because the violation is so small, we need to  rule out the possibility that the measured EAs are not correct, and that more accurate values might restore convexity.
A literature search reveals that the EA of LiCl and O$_2$ are known very precisely,~\cite{O2-Reference,LiCl-Reference} but the value for HNO$_3$ is not~\cite{HNO3-Reference}.
With the aim to clearly identify a violation, we therefore simulate how measurement errors affect the convexity violation by optimizing 3000 complexes with EAs drawn from normal distributions $\mathcal{N}(\text{EA},\tfrac14\text{Err}^2)$ incorporating $2\sigma$ errors.
This analysis reveals that only one in two cases satisfy Eq.~\eqref{eqn:Violation} and that HNO$_3$ (the main source of error) should be replaced.

Identifying a suitable replacement candidate for HNO$_3$ requires a more comprehensive search, so we turn to the searchable database~\cite{NIST:EAList} of ion properties maintained by the United States' National Institute of Standards and Technology (NIST).
We identify CS$_2$~\cite{CS2-Reference} as an excellent candidate as it: i) has an EA similar to HNO$_3$; ii) but slightly lower, which has benefits for violation; and iii) that is known quite precisely.
Repeating the error simulations for CS$_2$, as shown in Figure~2 of the main text, reveals that it leads to convexity violations in all 3000 simulations, indicating a nearly guaranteed violation.
We therefore settle on LiCl, O$_2$ and CS$_2$ as a set of molecules that stringently meet {\bf Condition A}.

\begin{figure*}
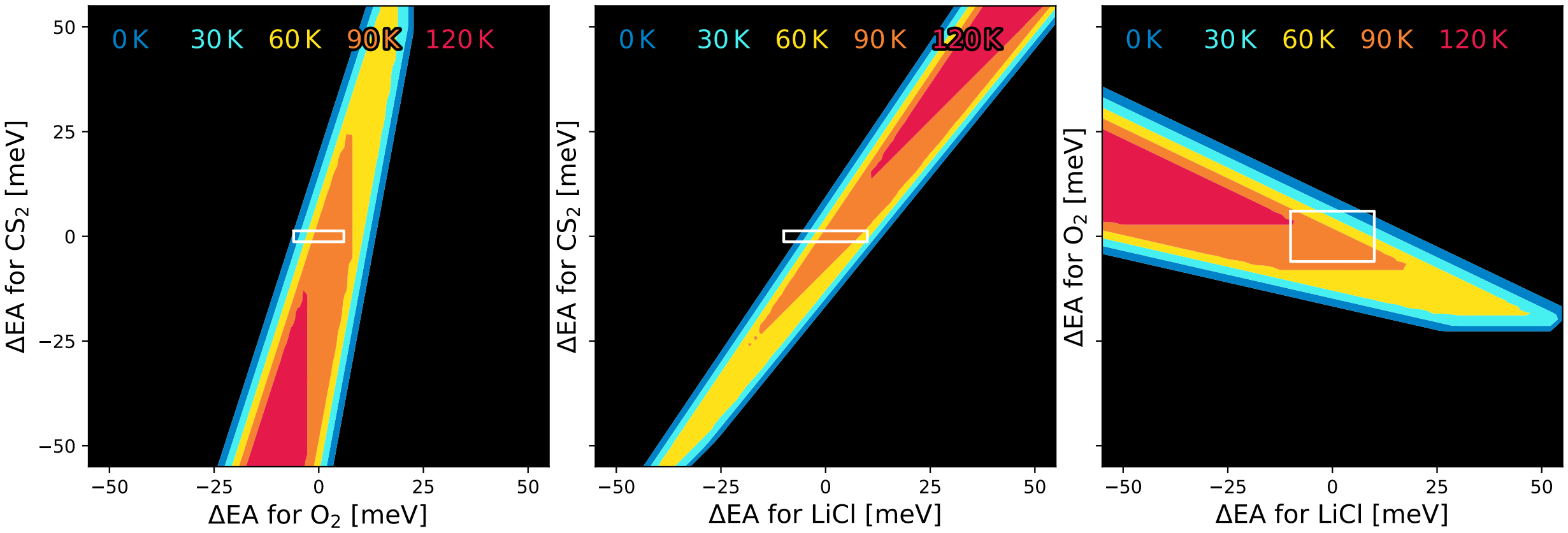

\includegraphics[width=0.99\linewidth]{{{FigSystematicErrors}}}\\
\caption{Contour plots showing the effect of errors (in meV) in the measured electron affinities (EA) of constituents.
The black region indicates that convexity violation is unlikely to occur.
The colored contours indicate a lower bound for effective temperatures ($\approx$ half the value in cal) of predicted violations with blue being most difficult to realise.
The white rectangle shows the experimental error bars of $\pm 10$~meV, $\pm 6$~meV and $\pm 1.3$~meV for LiCl, O$_2$ and CS$_2$, respectively.
}\label{sfig:Systematic}
\end{figure*}

\subsubsection*{Stress testing {\Complex}}

Finally, we note that the EAs reported in the NIST data may also suffer from systematic errors larger than reported.
Furthermore, it may be difficult to hold molecules precisely in place, even after advances in molecular tweezing.
We therefore stress test the complex, to understand the impact of property changes on convexity violation.

Supplementary Figure~\ref{sfig:Systematic} shows the effect of more major changes to electron affinities than would be obtained from the reported experimental error bars.
It reveals that the conditions for convexity violation are tight, but that errors can be signficantly higher than reported, whilst still violating convexity.
Note, the figure is generated with the molecular positions at fixed ratios so represents a lower bound to the actual violation.
Figure~2 of the main text allows geometries to independently relax so captures more possible violations.

\begin{figure*}
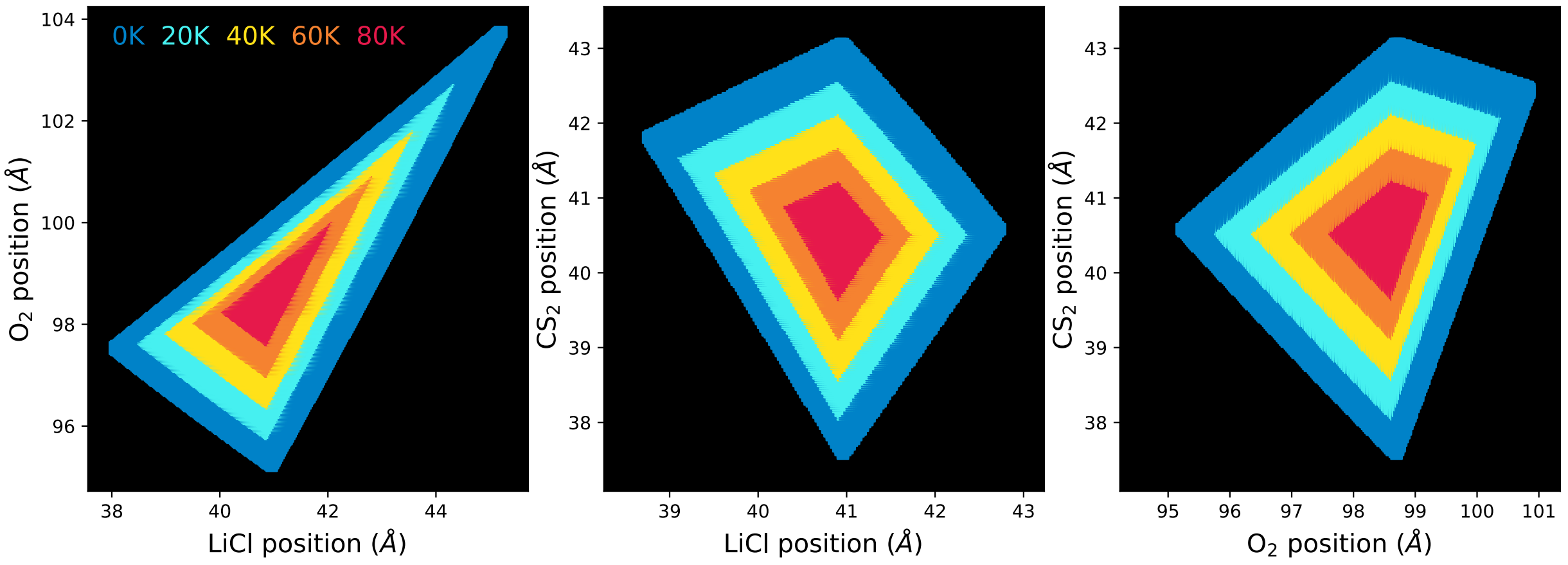

\includegraphics[width=0.99\linewidth]{{{FigConvexity_Violation_vs_Molecular_Position}}}\\
\caption{Contour plots showing the sensitivity of convexity violation to the molecular positions. 
The black region indicates that convexity violation is unlikely to occur.
The colored contours indicate a lower bound for effective temperatures ($\approx$ half the value in cal) of predicted violations with blue being most difficult to realise. On the left, the position of LiCl at $+ 40.958$~{\AA} and O$_2$ at $+ 98.696$~{\AA} on the $x$-axis is varied. In the middle, the position of LiCl at $+ 40.958$~{\AA} on the $x$-axis and CS$_2$ at $+ 40.582$~{\AA} on the $y$-axis is varied. On the right, the position of O$_2$ at $+ 98.696$~{\AA} on the $x$-axis and CS$_2$ at $+ 40.582$~{\AA} on the $y$-axis is varied. In each case, the position of the other four molecules are kept fixed at $\pm 40.958$~{\AA} on the x-axis, $\pm 98.696$~{\AA} on the x-axis and $\pm 40.582$~{\AA} on the y-axis for LiCl, O$_2$ and CS$_2$ respectively. Here, the total energy of the supra-molecular complex in the double, triple and quadruple anion states was evaluated using Eq.~(4) of the main text without the inclusion of energetic corrections from inter-molecular perturbation theory.  
}\label{sfig:Molecular_Position_Dependence}
\end{figure*}

Supplementary Figure~\ref{sfig:Molecular_Position_Dependence} shows the sensitivity of convexity violation to changes in the molecular positions.
Varying the position of only two molecules along the $x$ or $y$ axes and keeping the position of the  other four molecules fixed at their idealised locations, results in a narrow regime of $\sim 5$~{\AA} over which convexity is violated.
This places a significant burden on the molecular positioning precision required for the experimental realisation of convexity violation in  the {\Complex} supra-molecular complex.

\subsection*{Condition B}

We are now ready to address {\bf Condition B,} by including additional quantum mechanical terms that we neglected in our screening.
Several terms can be eliminated easily:
i) as our focus is on electronic contributions we can ignore the nuclear energy terms;
ii) we can ignore overlap and kinetic energy terms that decay exponentially with distance (we will return to these terms later);
iii) we can eliminate dipole terms by aligning each molecule so that its dipole lies along the $z$ axis -- which is possible for both neutral and anion systems because of molecular symmetries.
This leaves contributions from the quadrupole and higher terms, second-order dipole corrections, dispersion and magnetic interactions.
We will now proceed to theoretically evaluate these additional contributions to reveal that higher order terms contribute at over an order of magnitude less than the leading order contributions already considered.

\newcommand{\Th}{\hat{T}}
\newcommand{\Wh}{\hat{V}_{ee}}
\newcommand{\vh}{\hat{V}_{en}}
\newcommand{\II}{\text{int}}
\renewcommand{\IJ}{\text{bet}}
The ground state energy of the neutral complex may be written as,
\begin{align}
    E_0=&\ibraketop{\Psi_0}{\Th + \Wh + \vh}{\Psi_0}
    = \sum_I \ibraketop{\psi_I}{\Th + \Wh^{\II} + \vh^{\II}}{\Psi_I}
    \equiv \sum_{I}e_{0,I}\;,
\end{align}
where $\Wh$ and $\vh$ are the electron-electron and electron-nuclear interaction operators, and superscript `$\II$' indicates that only internal interactions (i.e., those in the vicinity of each atom) need to be accounted for because the net nuclear charge is totally cancelled by the net electronic charge in each molecule.
This expression is exact up to infinitesimal errors caused by wave function overlap between different molecules in the complex.

\begin{figure}[t!b]
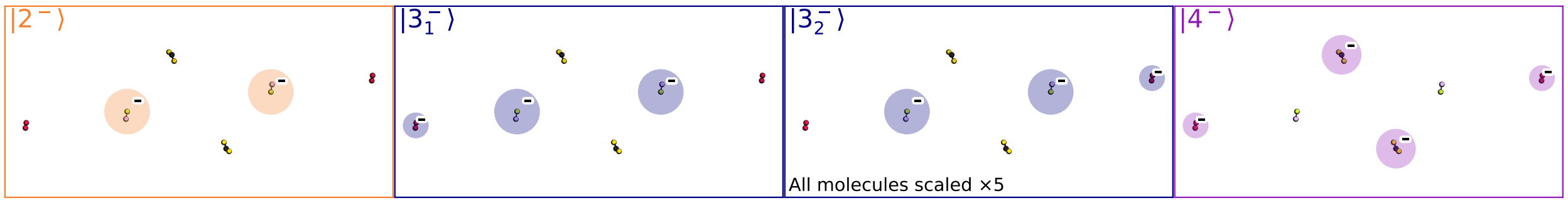

    \includegraphics[width=\linewidth]{{{FigStates_LiCl_O2_CS2}}}
    \caption{Illustration of anion radii at which densities are less than $10^{-6}$~Bohr$^{-3}$, so can be treated as negligible.
    In no case are radii close to touching, supporting a standard perturbation treatement of induced field contributions between anions and other molecules.}
    \label{fig:States}
\end{figure}

For anions we do need to consider interactions arising from molecules with a negative charge, which induce changes as power laws of the distance and can thereby meaningfully contribute to the small energy differences under consideration.
Intermolecular perturbtation theory lets us write,
\begin{align}
    E_0^{N-}=&\sum_{I\notin\va}e_{0,I} + \sum_{I\in\va}[e_{0,I} - \EA_I] + V_C
    + \Delta E_1^{N-} + \Delta E_2^{N-} + \ldots\;,
    \label{eqn:SeriesExpansion}
\end{align}
where the first two terms are energies of the unperturbed neutral and anion molecules, the third term is the  classical interaction, $V_C=\half\sum_{J\neq J'\in \va}\tfrac{1}{D_{JJ'}}$ (for $D_{JJ'}=|\vR_J-\vR_{J'}|$) between point charges, and the remaining terms include higher order contributions to be discussed below.

We note that the anions do not overlap, as illustrated in Supplementary Figure~\ref{fig:States}, which supports the expansion of Eq.~\eqref{eqn:SeriesExpansion}.
Nonetheless, before continuing further, we mention an exotic possibility: could the degenerate triple-anion states form a stabilized superposition that restores the convexity condition?
There is nothing in our analysis that suggests that such superpositions exist, unless enabled by violations of charge super-selection rules.
However, the exotic nature of convexity violation means that the possibility cannot be ruled out.
We now proceed under the assumption that a standard perturbation treatment is correct.

We can understand the first order term, $\Delta E_1$, by applying the Hellmann-Feynman theory to each molecule, and using the change in potential from excess charges elsewhere as a perturbation.
That is, by considering the impact of a change from $v_I$ (isolated molecule) to $v_I + \delta v_I$ (in the presence of distant anions).
We obtain,
\begin{align}
    \Delta E_1
    =&\sum_I \int \{ n[v_I](\vr) - z(\vr) \}\delta v_I(\vr) d\vr
\end{align}
where $n[v_I]$ is the electron density of the molecule and $z(\vr)$ is its nuclear density (i.e., point charges) -- the nuclear contribution comes from $\vh^{\IJ}$.
We evaluate $\delta v_I=\sum_{J\neq I,J\in\va}\tfrac{1}{D_{IJ}}$ as arising from point charges on anions, due to the large distance between molecules; which is then further resolved into a multipole expansion on molecule $I$.

The second order change, $\Delta E_2$, reflects the fact that even the weak external potentials, $\delta v_I$, can induce a change to the local density.
These induced changes in density interact with the potential perturbation to yield,
\begin{align}
    \Delta E_2=\int \Dp{\epsilon}n[v_I+\epsilon\delta v](\vr) \delta v(\vr) d\vr
    =&-\sum_I \int \delta v_I(\vr) \chi[v_I](\vr,\vrp) \delta v_I(\vrp) d\vr d\vrp\;,
\end{align}
where $\chi[v](\vr,\vrp)=\tfrac{\delta n[v](\vr)}{\delta v(\vrp)}$ is the (static) density-density response function.
This is non-zero only for the dipole and higher contributions (where each contributes at $1/R^2$ less than the previous), so we may approximate $\delta v_I$ as coming from dipoles only.

Finally, in addition to the direct perturbation theory expansion terms given above, we also need to consider two additional terms that can potentially contribute at similar magnitude.
Firstly, the magnetic interaction ($E_{\text{mag}}$) between oxygens, decays as $1/D^3$.
However, the magnetic interaction between O$_2$ molecules has previously been evaluated~\cite{Obata2013} to be $\ll 1$~meV$=23$~cal/mol at 6~{\AA} and, due to its $1/D^3$ decay, will be negligible at the length scale of the complex.
Secondly, the van der Waals dispersion interaction ($E_{\text{vdW}}$) between all molecular pairs decays as $1/D^6$, but is always the same sign so can potentially be significant.
The dispersion energy may be obtained from the Casimir-Polder formula,~\cite{Casimir1948}
\begin{align}
    E_{\text{vdW}}=&\sum_{JJ'}\frac{\frac{3}{\pi}\int_0^{\infty}
    \text{tr}[\ten{A}_J^{(-)}(i\omega)\ten{A}_{J'}^{(-)\dag}(i\omega)] d\omega}{2D_{JJ'}^6}
\end{align}
Here $[\ten{A}(i\omega)]_{xy}=\int \chi(\vr,\vrp;i\omega) x d\vr y' d\vrp$ (and $xx$, $xz$ etc) is a $3\times 3$ Hermitian tensor derived from the frequency-dependent response function.
In practice, we evaluate $C_{6,XX}$ for all species and use the sufficiently accurate~\cite{Gould2016-CP} approximation
$C_{6,XY}\approx 2C_{6,XX}C_{6,YY}/[C_{6,YY}\tfrac{A_X}{A_Y} + C_{6,XX}\tfrac{A_Y}{A_X}]$
(where $A_X=\text{tr}[\ten{A}]/3$) for mixed-species interactions.

The complete cluster energy expression that we evaluate is thus,
\begin{align}
    \Delta E^{N-}(\va):=&-\sum_{J\in\va}\text{EA}_J
    + \frac12\sum_{J\neq J'\in \va}\frac{1}{|\vR_J-\vR_{J'}|}
    + \Delta E_1 + \Delta E_2 + E_{\text{vdW}}
    \label{eqn:DeltaEFull}
\end{align}
where the first two terms are the `classical' energy, while the remaining terms are discussed above.
We remind that we are able to eliminate the dipole contribution to $\Delta E_1$ by aligning the molecules so that their dipole lie on the $z$ axis, which makes the quadropole its dominant contributor.
Thus, by calcuating $n(\vr)$ and $[\ten{A}(i\omega)]_{zz}$, we are able to evaluate both terms.
Table~2 of the main text shows the experimental (EA), theoretical (Coulomb) and first-principles energies (all others) used in our final calculation.
It reveals that the additional terms contribute just 6.4\% of Eq.~\eqref{eqn:Violation}, after taking differences.
The violation is thus preseved once the additional terms are included.

Interestingly, the `classical' energy (i.e., without $\Delta E_1$ and $\Delta E_2$ and ignoring all quantum degeneracies) of the triple anion is 6-fold degenerate (3 matched pairs) when the convexity conjecture is maximally violated.
The additional quantum term stabilise one pair relative to the other two, to yield a 2-fold degenerate ground state.

\subsubsection*{Technical details}

The extreme sensitivity of these results to minor details of quantum physics means we need to be careful to ensure that our calculations are qualitatively correct, and sufficiently quantitatively accurate.
We therefore carry out calculations using the high-accuracy $\omega$B97x~\cite{DFA:wb97x} density functional approximation.
We use the augmented \texttt{def2-tzvppd} basis set to compute accurate polarisabilities and use \texttt{def2-universal-jkfit} for density fitting of integrals.
Standard DFT calculations of LiCl and CS$_2$ are done using \texttt{psi4}.

Importantly, O$_2$ has a degenerate anion whose response properties are sensitive to a proper treatment of symmetries.
We therefore employ ensemble DFT calculations~\cite{Gould2026} in all neutral and anionic O$_2$ calculations to preserve the appropriate restricted-spin cylindrical symmetry in the effective potential throughout the self-consistency cycle.
We thereby ensure the appropriate spin and spatial degeneracy of $\pi$ orbitals and ground state wave function energies.
These ensemble DFT calculations yield the densities, $n[v]$, for use in the final energy expressions; and also the non-interacting response function, $\chi_0$, that we use to approximate properties based on its interacting counterpart, $\chi$ (noting that $\|\chi_0\|>\|\chi\|$ ensures that we provide an upper bound to the magnitude of $\Delta E_2$ and $E_{\text{vdW}}$).
Calculations are done using \texttt{Broadway} with \texttt{psi4} as a backend.

\FloatBarrier
\clearpage

\section{Identifying atomic complexes that violate the convexity conjecture}

The atomic complexes were identified by conducting an explicit search over planar complexes of the form [A$_2$B$_2$C$_2$]$^{3-}$ with the same symmetry as that of Di Marino et al’s model~\cite{DiMarino2024}. The total energy of the atomic complexes in the double, triple and quadruple anion states were evaluated using Eq.~(4) of the main text without the inclusion of energetic corrections from inter-molecular perturbation theory.
Convexity violation was tested for each unique combination of atoms from Hydrogen to Krypton using experimental reference electron affinities~\cite{wiki:EA}.

The optimisation was done in two stages.
In the initial coarse grid search, each unique combination of atoms was tested for convexity violations for a grid of values of $X_1$, $X_2$ and $Y_1$, which were scaled from $0.5$ to $2.0$ of their respective molecular reference value in increments of $0.1$. 
The reference geometry was provided by the geometry of the (LiCl$_2$)$_2$(O$_2$)$_2$(CS$_2$)$_2$ molecular complex, with LiCl at $\pm  40.958$~{\AA} ($\pm X_1$) and O$_2$ at $\pm 98.696$~{\AA} ($\pm X_2$) on the $x$-axis and CS$_2$ at  $\pm 40.582$~{\AA} ($\pm Y_1$) on the $y$-axis.
34 atomic complexes which violate the convexity condition were identified from the course grid search.

The geometry of these 34 atomic complexes was then optimised by minimising the negative value of the fundamental bandgap over the limited intervals $\left(\frac{X_1^{\rm c}}{X_1^{\rm m}}\pm0.2\right)X_1^{\rm m}$, $\left(\frac{X_2^{\rm c}}{X_2^{\rm m}}\pm0.2\right)X_2^{\rm m}$ and $\left(\frac{Y_1^{\rm c}}{Y_1^{\rm m}}\pm0.2\right)Y_1^{\rm m}$, where the superscipts $c$ and $m$ refer to the geometry from the course grid search and molecular reference respectively.
These 34 atomic complexes and optimised geometries are listed in Supplementary Tables~\ref{tab:Atoms} and \ref{tab:Atoms2}.

\begin{table}
\caption{Atomic complexes that violate the convexity conjecture in the `mapped' model.
Systems are sorted from greatest through to least violation.
All energies are in kcal/mol and optimised positions are in {\AA}.
The fundamental gap (FG) and experimental reference Electron Affinities (EA) of atoms A, B and C are also reported.
\label{tab:Atoms}
}
\begin{ruledtabular}\begin{tabular}{lll|r|rrr|rrr}
\input{{{ACTable.tex}}}
\end{tabular}\end{ruledtabular}
\end{table}

\begin{table}
\caption{Continuation of Table~\ref{tab:Atoms}
\label{tab:Atoms2}
}
\begin{ruledtabular}\begin{tabular}{lll|r|rrr|rrr}
\input{{{ACTable2.tex}}}
\end{tabular}\end{ruledtabular}
\end{table}

\FloatBarrier
\clearpage

\section{Thermal ensembles as tests of Q-SSR}

\newcommand{\an}{{-}}
\newcommand{\nt}{$\circ$}

\begin{figure}[b!]
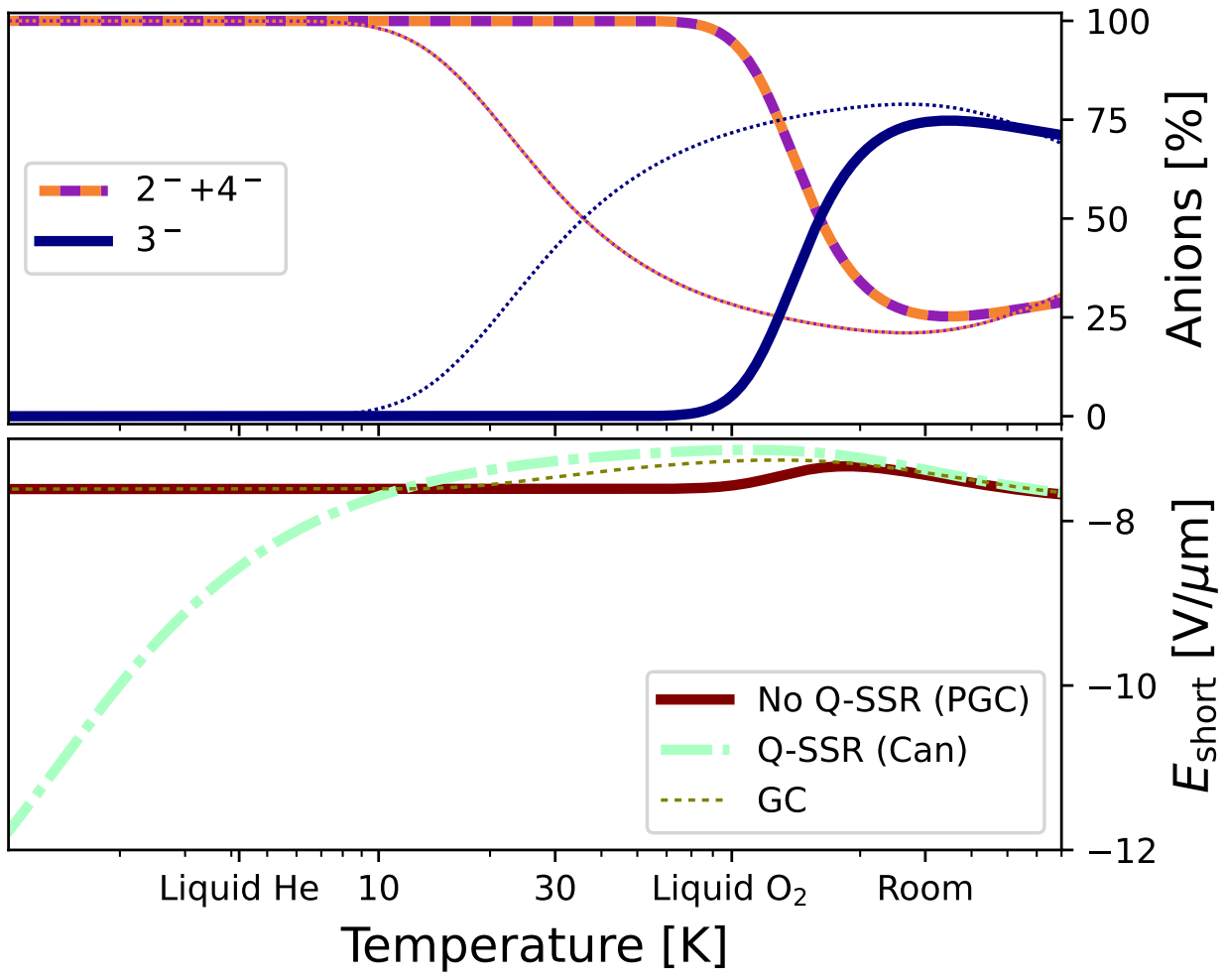

\includegraphics[width=0.5\linewidth]{{{FigThermal_Canonical}}}
\caption{{\bf Top}: Fraction of combined double ($2^-$) and quadruple ($4^-$) anions (averaged triple anion), and genuine triple anions ($3^-$) for a Q-SSR violating pseudo grand canonical (PGC, thick lines); and a Q-SSR consistent grand canonical (GC, thin lines) ensembles.
The canonical ensemble (Can) is always 100\% triple anion.
{\bf Bottom}: Field on a test charge in the plane of but outside the short axis of the complex for the PGC (thick lines), Can (thick dash-dot lines) and GC (thin dotted lines) ensembles.}\label{fig:Thermal}
\end{figure}

By virtue of violating the convexity conjecture, the (LiCl)$_2$(O$_2$)$_2$(CS$_2$)$_2$ complex offers a stringent test case of both the charge and lepton number SSRs.
To see this, let us first assume that Q-SSR applies to electrons and that we can control the environment to ensure that electrons cannot be exhanged with a bath, but energy can.
It follows from Q-SSR that the domminant low-temperature quantum states of the triple anion are the degenerate ground state, $\iket{3_1^-}$ and $\iket{3_2^-}$, with other arrangements of charge also relevant.
All other electron counts are forbidden by Q-SSR.
If we allow energy to be exchanged with a thermal bath, the triple-anion should behave like a canonical ensemble, $\hat{\Gamma}_{\text{can.}}\propto \sum_{\va^3}D_{\va}e^{-\beta E^{3-}(\va^3)}\iout{\Psi^{3-}(\va^3)}$, formed on the different arrangements of anions, where $D_{\va}$ is the total degeneracy of the anions with arrangement $\va$.

By contrast, let us instead assume that Q-SSR doesn't apply to electrons.
Functionally, and despite ensuring that electrons cannot be exchanged with a bath, the thermal state should behave more like a grand canonical ensemble than a canonical one, i.e., it  forms a pseudo-grand canonical (PGC) ensemble.
Importantly, because the energy is non-convex the PGC distribution is sharply peaked at low-temperatures for (a superposition of) $q=2$ and $q=4$, like the case of a grand canonical ensemble where the distribution is allowed by particle exchange.
If Q-SSR is obeyed, the canonical ensemble can only ever have $q=3$, regardless of non-convexity.
Both PGC and true grand canonical ensemble anion fractions are shown in Supplementary Figure~\ref{fig:Thermal} (top).

The psuedo-grand canonial ensemble that describes the Q-SSR violating state behaves very different to the canonical ensemble, which has 100\% triple anions at all temperatures, by definition.
Moreover, Q-SSR or its violation has a macroscopic effect on the electric field, because the `choice' of ensemble leads to different arrangements of charge for low temperatures and thus different electric fields.
The temperature dependence of a field 150~{\AA} from the complex center along the short complex axis is shown in Supplementary Figure~\ref{fig:Thermal} (bottom), revealing substantially different behaviours.
Thus, if exchange of electrons with the bath can be prevented, the thermal behaviour of the complex provides an explicit macroscopic test of Q-SSR which allows for experimental verification of Q-SSR.
Supplementary Figure~\ref{fig:Thermal} (bottom) reveals that the field on the test charge decreases in magnitude with temperature if electrons obey Q-SSR but are not allowed to interact with an electron bath; but remains relatively constant if they do not.

\subsection*{Further details}

\begin{table}
  \caption{The ions are identified as left/right, left/right, up/down pairs of LiCl, O$_2$ and CS$_2$ with a circle indicating a neutral atom and a {-} for an anion.
  All energies are given in K, relative to the lowest energy triple anion energy.
  Note, the neutral cluster is 9-fold degenerate (from triplet degeneracies in O$_2$) with an energy of $12835$~K while the sextuple-ion is 256-fold degenerate (from combinations of doublet spin and spatial degeneracies in O$_2^-$) with an energy $6834$~K.
  \label{tab:AllState}
  }
\begin{tabular}{lrrrrrrrrrr}
Ions & \an\nt\nt\nt\nt\nt & \nt\an\nt\nt\nt\nt & \nt\nt\nt\nt\an\nt & \nt\nt\nt\nt\nt\an & \nt\nt\an\nt\nt\nt & \nt\nt\nt\an\nt\nt \\
$E$  &   5954 &   5954 &   6424 &   6424 &   7636 &   7636\\
$D$  &     18 &     18 &     18 &     18 &     12 &     12\\
\hline
Ions & \an\an\nt\nt\nt\nt & \an\nt\nt\an\nt\nt & \nt\an\an\nt\nt\nt & \nt\nt\nt\nt\an\an & \an\nt\nt\nt\an\nt & \nt\an\nt\nt\an\nt & \an\nt\nt\nt\nt\an & \nt\an\nt\nt\nt\an & \nt\nt\an\nt\nt\an & \nt\nt\an\nt\an\nt \\
$E$  &   1111 &   1951 &   1951 &   2071 &   2438 &   2438 &   2438 &   2438 &   2791 &   2791\\
$D$  &     36 &     24 &     24 &     36 &     36 &     36 &     36 &     36 &     24 &     24\\
Ions & \nt\nt\nt\an\nt\an & \nt\nt\nt\an\an\nt & \nt\nt\an\an\nt\nt & \nt\an\nt\an\nt\nt & \an\nt\an\nt\nt\nt \\
$E$  &   2791 &   2791 &   3284 &   3647 &   3647\\
$D$  &     24 &     24 &     16 &     24 &     24\\
\hline
Ions & \an\an\nt\an\nt\nt & \an\an\an\nt\nt\nt & \nt\an\an\nt\nt\an & \an\nt\nt\an\an\nt & \an\nt\nt\an\nt\an & \nt\an\an\nt\an\nt & \nt\nt\nt\an\an\an & \nt\nt\an\nt\an\an & \nt\nt\an\an\nt\an & \nt\nt\an\an\an\nt \\
$E$  &      0 &      0 &      2 &      2 &      2 &      2 &      4 &      4 &      5 &      5\\
$D$  &     48 &     48 &     48 &     48 &     48 &     48 &     48 &     48 &     32 &     32\\
Ions & \an\nt\an\an\nt\nt & \nt\an\an\an\nt\nt & \an\an\nt\nt\an\nt & \an\an\nt\nt\nt\an & \nt\an\nt\nt\an\an & \an\nt\nt\nt\an\an & \an\nt\an\nt\an\nt & \an\nt\an\nt\nt\an & \nt\an\nt\an\an\nt & \nt\an\nt\an\nt\an \\
$E$  &    491 &    491 &    491 &    491 &    982 &    982 &   1697 &   1697 &   1697 &   1697\\
$D$  &     32 &     32 &     72 &     72 &     72 &     72 &     48 &     48 &     48 &     48\\
\hline
Ions & \nt\nt\an\an\an\an & \an\an\an\an\nt\nt & \nt\an\an\an\nt\an & \an\nt\an\an\nt\an & \nt\an\an\an\an\nt & \an\nt\an\an\an\nt & \an\nt\nt\an\an\an & \nt\an\an\nt\an\an & \an\an\an\nt\nt\an & \an\an\an\nt\an\nt \\
$E$  &  -1216 &   -264 &    107 &    107 &    107 &    107 &    111 &    111 &    946 &    946\\
$D$  &     64 &     64 &     64 &     64 &     64 &     64 &     96 &     96 &     96 &     96\\
Ions & \an\an\nt\an\an\nt & \an\an\nt\an\nt\an & \an\nt\an\nt\an\an & \nt\an\nt\an\an\an & \an\an\nt\nt\an\an \\
$E$  &    946 &    946 &   1806 &   1806 &   1930\\
$D$  &     96 &     96 &     96 &     96 &    144\\
\hline
Ions & \an\nt\an\an\an\an & \nt\an\an\an\an\an & \an\an\an\an\an\nt & \an\an\an\an\nt\an & \an\an\an\nt\an\an & \an\an\nt\an\an\an \\
$E$  &   1789 &   1789 &   2259 &   2259 &   3964 &   3964\\
$D$  &    128 &    128 &    128 &    128 &    192 &    192\\
\hline
\end{tabular}
\end{table}

Here, we provide further details on the ensembles shown in Supplementary Figure~\ref{fig:Thermal}.
By restricting to the low-temperature regime (i.e.,  temperatures lower than 600~K$~\approx 1.2$~kcal) we can ignore contributions from excited states of individual molecules as they are too high in energy to be easily accessed and thus contribute negligbly to the thermal ensemble.
Thus, the thermal ensembles may be formed on accessible arrangements of anions, which are nearly (or in some cases explicitly) degenerate at the relevant thermal energies.

When Q-SSR are obeyed, and energy but not electrons is exchange with the bath, the system is represented by an ensemble,
\begin{align}
    \hat{\Gamma}_{\text{can}}^{3-}(\beta) =&[Z_{\text{can}}(\beta)]^{-1}
    \sum_{\va^3} D_{\va^3}e^{-\beta E^{3-}(\va^3)}
    \iout{\Psi^{3-}(\va^3)}\;,
\end{align}
involving triple anions in all possible arrangements of charge. Here, $\va_3$ labels the geometry (i.e., which of the three atoms are anions), $Z_{\text{can}}^{3-}=\sum_{\va^3} D_{\va^3}e^{-\beta E^{3-}(\va^3)}$ is the partition function in that geometry, and $D_{\va^3}$ is the degeneracy of the given anion geometry.
The degeneracy comes from a factor of two for every anion (because the excess electron can be $\uparrow$ or $\downarrow$) and an additional factor of three for every neutral O$_2$ (because of the triplet ground state) or two for every O$_2$ anion (because the excess electron can occupy a $\pi_x$ or $\pi_y$ orbital).
Supplementary Table~\ref{tab:AllState} shows energies and degeneracy factors for all low-lying anions.

The grand canonical ensemble may be defined in terms of canonical ensembles.
We obtain,
\begin{align}
    \hat{\Gamma}_{\text{gcan}}^{3-}(\beta)
    =&[Z_{\text{gcan}}^{3-}(\beta)]^{-1}
    \sum_{Q=0}^{6} Z_{\text{can}}^{Q-}(\beta) e^{\beta\mu Q}
    \hat{\Gamma}_{\text{can}}^{Q-}\;,
    &
    Z_{\text{gcan}}^{3-}(\beta)=&\sum_{Q=0}^{6} Z_{\text{can}}^{Q-}(\beta) e^{\beta\mu Q}
\end{align}
which, unsurprisingly, includes a mix of different states.
Importantly, because the energy is non-convex we obtain $\hat{\Gamma}_{\text{gcan}}^{3-}(\beta\to\infty)\to \half[ \hat{\Gamma}_{\text{can}}^{2-}(\beta) + \hat{\Gamma}_{\text{can}}^{4-}(\beta) ]$, i.e., the low-temperature behavious is a mix of double and quadruple ions.

If we retain a canonical ensemble, but allow Q-SSR to be violated we also need to consider superpositions of double and quadruple anions as these are lower then or comparable to the energy of the pure triple anion.
Thus, the lowest-lying ground and excited states of a Q-SSR violating triple anion are,
\begin{align}
    \iket{\tilde{\Psi}^{3-}(\va^2,\va^4)}\equiv &\tfrac{1}{\sqrt{2}}[ \iket{\Psi^{2-}(\va^2)} + e^{i\phi}\iket{\Psi^{4-}(\va^4)}]\;,
    &
    \tilde{E}^{3-}(\va^2,\va^4)\equiv& \frac{E^{2-}(\va^2) + E^{4-}(\va^4)}{2}
    \\
    \iket{\Psi^{3-}(\va_3)}\equiv& \text{pure}
    &
    E^{3-}(\va^3)\equiv& \text{pure}\;.
\end{align}
For low temperatures, the canonical ensemble describing this system is thus,
\begin{align}
    \hat{\Gamma}=&
    (Z_{\text{pgc}}^{3-})^{-1}\bigg[
    \sum_{\va^3} D_{\va^3}e^{-\beta E^{3-}(\va^3)}
    \iout{\Psi^{3-}(\va^3)}\;,
    \nonumber\\&
    ~~~~~~~~~+ 
    \sum_{\va^{2}}D_{\va^{2}}\sum_{\va^{4}}D_{\va^{4}}
    e^{-\beta \frac{E^{2-}(\va^{2}) + E^{4-}(\va^{4})}{2}}
    \iout{\tilde{\Psi}^{3-}(\va^{2},\va^{4})}
    \nonumber\\&
    ~~~~~~~~~+ 
    \sum_{\va^{1}}D_{\va^{1}}\sum_{\va^{5}}D_{\va^{5}}
    e^{-\beta \frac{E^{3-}(\va^{1}) + E^{5-}(\va^{5})}{2}}
    \iout{\tilde{\Psi}^{3-}(\va^{1},\va^{5})}
    \nonumber\\&
    ~~~~~~~~~+ 
    \sum_{\va^{0}}D_{\va^{0}}\sum_{\va^{6}}D_{\va^{6}}
    e^{-\beta \frac{E^{0}(\va^{0}) + E^{6-}(\va^{6})}{2}}
    \iout{\tilde{\Psi}^{3-}(\va^{0},\va^{6})}
    \bigg]
\end{align}
where $Z_{\text{pgc}}^{3-}=\sum_{\va^3} D_{\va^3}e^{-\beta E^{3-}(\va^3)}+ \sum_{\va^{2}}D_{\va^{2}}\sum_{\va^{4}}D_{\va^{4}}
e^{-\beta \frac{E^{2-}(\va^{2}) + E^{4-}(\va^{4})}{2}} + \ldots$.
The first term is therefore like a standard canonical ensemble, but the others account for the Q-SSR-violating superpositions: the low-energy double/quadruple anion superposition as well as its higher energy single/quintuple anions and neutral/sextuple counterparts.

Importantly, it is the second term that dominates at very low temperatures, leading to an ensemble with a \emph{de facto} equal mixture of double and quadruple anions.
Since this behaviour is similar to the grand canonical ensemble we therefore call it a psuedo-grand canonical (PGC) ensemble.
The similarities and differences from the grand canoncial are more easily understood by writing expressions in terms of,
\begin{align}
P(\va^{Q-};\beta):=& D_{\va^Q}e^{-\beta E^{Q-}(\va^Q)}\;,
&
Z_{\text{can}}^{Q-}(\beta):=\sum_{\va^Q}P(\va^{Q-};\beta)\;.
\end{align}
Then,
\begin{align}
Z_{\text{pgc}}^{3-}(\beta)=&Z_{\text{can}}^{3-}(\beta)
+ Z_{\text{can}}^{2-}(\tfrac{\beta}{2})Z_{\text{can}}^{4-}(\tfrac{\beta}{2})
+ Z_{\text{can}}^{1-}(\tfrac{\beta}{2})Z_{\text{can}}^{4-}(\tfrac{\beta}{2})
+ Z_{\text{can}}^{0}(\tfrac{\beta}{2})Z_{\text{can}}^{6-}(\tfrac{\beta}{2})
\end{align}
which, despite not being of the same form as $Z_{\text{can}}$ or $Z_{\text{gcan}}$, has more similarities to the latter than the former.
Finally, assuming that any non-commutative contributions from operators can be ignored lets us write $\ibraketop{\Psi^{3-}(\va^{2},\va^{4})}{\hat{O}}{\Psi^{3-}(\va^{2},\va^{4})}
=\half [\ibraketop{\Psi^{2-}(\va^{2})}{\hat{O}}{\Psi^{2-}(\va^{2})} + \ibraketop{\Psi^{4-}(\va^{4})}{\hat{O}}{\Psi^{4-}(\va^{4})}]$ and thus,
\begin{align}
\hat{\Gamma}_{\text{pgc}}^{3-}:=&[Z_{\text{pgc}}^{3-}(\beta)]^{-1}
\bigg[
\sum_{\va^3}P(\va^{3-};\beta)\iout{\va^3}
+\sum_{0<Q\leq 6,Q\neq 3}
\frac{Z_{\text{can}}^{(6-Q)-}(\tfrac{\beta}{2})}{2}
\sum_{\va^Q}P(\va^{Q-};\tfrac{\beta}{2})\iout{\va^Q}
\bigg]
\\
\equiv&
[Z_{\text{pgc}}^{3-}(\beta)]^{-1}\sum_{Q=0}^6\tilde{P}(\va^Q;\beta)\iout{\Psi^{Q-}(\va^Q)}.
\end{align}
That is, the prefactor for a $Q$-anion is,
\begin{align}
\tilde{P}(\va^Q;\beta)=&
\begin{cases}
P(\va^3;\beta) & Q=3\;,\\
\frac{Z_{\text{can}}^{(6-Q)-}(\tfrac{\beta}{2})}{2}P(\va^{Q-};\tfrac{\beta}{2})
& \text{otherwise}\;.
\end{cases}
\end{align}

\FloatBarrier
\clearpage

\section{Consequences for Exact DFT}

In the context of exact DFT, different ground state densities and energies will be predicted for the $q~=~3$ system if the universal variational functional is defined as a constrained search over pure states or a constrained search over ensembles. 
The former will result in the convexity violating total energy profile as detailed in Fig.~1 of the main text.
However, the latter will yield a ground-state energy and density which is the ensemble average of the $q=2$ and $q=4$ ground states.

Therefore, in the ensemble case, the total energy will remain convex but not strictly convex, i.e., $2E^N\leq E^{N-1}+E^{N+1}$, and the ground state density will by definition not be pure state $v$-representable or even $N$-representable.
In the case of the constrained search over ensembles, the total energy curve will be a linear interpolation between the $q=2$ and $q=4$ ground state energies for all negative values of charge on the interval $q\in[2,4]$, with no derivative discontinuity in the total energy at $q=3$.
This result is in line with previous work~\cite{Burgess2023}, which proves the convexity condition only for formulations of DFT that satisfy certain pre-conditions, most notably size-consistency, which is satisfied for the constrained search over ensembles but not for the constrained search over pure-states.

\FloatBarrier
\clearpage

\section{References}
\bibliography{Convexity}